\documentclass[aps,prl,reprint,superscriptaddress,nofootinbib,longbibliography]{revtex4-2}
\usepackage[T1]{fontenc}
\usepackage{amsmath,amssymb,microtype}
\usepackage{pgfplots}
\pgfplotsset{compat=1.18}
\usepackage[colorlinks=true,linkcolor=blue!55!black,citecolor=blue!55!black,urlcolor=blue!55!black]{hyperref}
\hypersetup{pdftitle={Charge Completeness from Missing Spins and Masses},pdfauthor={Laurentiu Rodina}}
\newcommand{\SU}{\mathrm{SU}}
\DeclareMathOperator{\Tr}{Tr}

\begin{document}
\title{Charge Completeness from Gravity and an Empty Higher-Spin Mass Window}
\author{Laurentiu Rodina}
\affiliation{Beijing Institute of Mathematical Sciences and Applications, Beijing 101408, China}
\date{December 8, 2026}

\begin{abstract}
We show that standard S-matrix assumptions and gravity strongly constrain the allowed spectrum of charged particles, and derive simple spectral conditions that imply the Completeness Hypothesis. For $\SU(2)$, we show a missing isospin requires isospin-one particles of every odd spin in precise mass windows. If even one window is empty the spectrum must contain every  isospin, proving completeness. We extend the mass test to other compact connected groups, exhibit the required mass ordering in a heterotic string spectrum, and show how it can follow from supersymmetry. Completeness holds, for example, whenever a neutral particle of spin $\ell>2$ is among the lightest existing states. 
\end{abstract}
\maketitle
\setcounter{secnumdepth}{2}

\section{Introduction}

The Completeness Hypothesis requires every charge allowed by a gauge group to occur in quantum gravity~\cite{PolchinskiCompleteness,BanksSeiberg}. Evidence for such swampland conjectures usually comes from black-hole physics, explicit string spectra, or holography~\cite{VafaSwampland,WeakGravity,SublatticeWGC,CausalityWGC,DiRusso:2025qpf,HarlowOoguri}. We ask how much of the charge spectrum follows from perturbative scattering in flat space, and what additional requirements beyond standard S-matrix principles can imply completeness.

The $S$-matrix bootstrap uses unitarity, analyticity, and crossing to constrain low-energy interactions~\cite{BootstrapIII,AdamsPositivity,CamanhoCausality,WhereString,CHMRS,SamplingGraviton,EFTHedron,Tolley,Extremal,IRrefPositiveMoments,SinhaZahedCrossing,IRrefBridgingBootstrap,DeprojectingEFThedron,Rodina:2026eji}. Dispersion relations also use low-energy data to constrain the masses and spins of heavier particles~\cite{IntoEFThedron,BermanSequential,BermanGeiser,ReverseBootstrap,UVrefMassiveHigherSpins,CarvingStrings,BootstrapStrings,UVrefTreeStringUnitarity,UVrefWhereTreeString,UVrefCornersIslands}. Dispersive methods have also been applied to gravitational effective theories~\cite{IRrefQuantumGravity,Tokuda:2020mlf,Alberte:2020jsk,Herrero-Valea:2020wxz,Herrero-Valea:2022lfd,IRrefGravityIslands,IRrefEinsteinGravity,IRrefGravitonWaves,NonProjectiveGravity,McPeak:2023wmq,IRrefNonForward,IRrefFinitePlanck,IRrefLongRange}, weak-gravity conjectures~\cite{CheungRemmenWGC,Andriolo:2018lvp,HamadaWGC,IRrefPositivityWGC,BoundingWGC,Tokareva:2025rta}, and particles with spin and internal symmetries~\cite{Bellazzini:2014waa,IRrefSpinningPositivity,IRrefConvexGeometry,IRrefCausalitySymmetry,IRrefMultifieldPositivity,UVrefStringyCompletions,Huang:2026ute}.

The universal graviton pole was shown to impose non-trivial constraints on what charges or irreps must exist in the UV theory~\cite{Hillman}. Iterating this requirement fills the generated Cartan charges for several groups, while a stronger high-energy bound on the crossing-odd amplitude suffices to establish representation completeness~\cite{Calisto2026,Calisto2025}. A natural question is whether positivity and crossing can give stronger constraints, or even prove completeness, without additional high-energy assumptions. Ref.~\cite{HalfCompleteness} established "half-completeness" by showing that if a massless scalar of integer isospin $j$ exists, then positivity requires either every integer isospin up to $j$ exists, or some higher isospin does.

In this letter we continue the study of standard assumptions, including positivity, and derive a mass constraint implied by each missing isospin. To start, we assume a (massless or massive) isospin-one scalar exists, we call $\chi_1$. Its multiparticle states already realize every integer isospin of $\mathrm{SU}(2)$, as the usual completeness hypothesis allows. Instead, we aim to prove a stronger fact, that gravity requires each isospin on an individual particle. We show that if scattering $\chi_1$ against any isospin $j$ particle $A_j$ does not produce isospin $j+1$, positivity requires the existence of odd spin $\ell\ge3$ isospin-one particles with masses $b(\ell)$ in windows fixed by the masses $M_0(\ell)$ of neutral particles
\[
 \frac{M_0(\ell-1)+M_0(\ell+1)}2\le
 b(\ell)\le\frac{3M_0(\ell+1)-M_0(\ell+3)}2.
\]
 If any single window is empty, every isospin must exist, and completeness follows.

For example, suppose the lightest particles in the spectrum include a neutral particle of any spin $\ell>2$. The spin-three window lies strictly below its mass and is therefore empty. This guarantees that every integer isospin occurs on an individual particle. We exhibit this mass ordering in a heterotic string family and show how supersymmetry enforces it in a six-dimensional example.

We work at tree level in weakly coupled gravity, with analyticity, crossing, and factorization on physical particles. We assume finitely many masses below any finite energy, finitely many spins at each mass, and no interacting massless spin above two~\cite{WeinbergSoft,CheungConsistency,PorratiNoGo,McGadyRodina}. We assume high-energy growth allowing twice-subtracted dispersion relations~\cite{HaringRegge} for the physical polarizations, transitions, and transfer averages used below. The scalar mass bounds hold in $D\ge5$ spacetime dimensions, and in $D\ge8$ we can iterate them on massive bosons of arbitrary spin. Section~\ref{app:dimensions} of the Supplemental Material states the additional conditions used in lower dimensions.

\section{The graviton sum rule}

In this section we review how the graviton pole is connected to UV states via dispersive representations.  Consider Lorentz scalars $A,B$ of masses $M(A),M(B)$ and isospins $a,b$, and the elastic scatterings
\[
 A+B\to A+B,\qquad A+\bar B\to A+\bar B.
\]
A produced
particle $X_I$ can have isospin $I=|a-b|,\ldots,a+b$. We label its mass
and Lorentz spin by $\nu=(M_\nu,\ell_\nu)$.

Let $A^{ijkl}(s,t)$ denote the elastic $AB\to AB$ amplitude, with
incoming charge indices $i,j$ and outgoing indices $k,l$. Crossing the two
$B$ legs exchanges $j\leftrightarrow l$ and $s\leftrightarrow u$
at fixed $t$, and we define the average of the $AB$ and $A\bar B$ amplitudes is
\begin{equation}
 \mathcal A^{ijkl}(s,t)
 =\frac12\bigl[A^{ijkl}(s,t)+A^{ilkj}(u,t)\bigr].
\end{equation}
The graviton preserves the charge on each line, giving
$\mathbf1^{ijkl}=\delta_{ik}\delta_{jl}$. The tensors $P_I^s$ and $P_I^u$ select total isospin $I$ in the direct and crossed collisions, respectively. 
The same amplitude can be expanded in the collision isospin $I$ or in the transferred isospin $K$,
\begin{equation}
 \mathcal A(z,t)
 =\sum_{I}\mathcal A_I^s(z,t)P_I^s
 =\sum_{K}\mathcal A_K^t(z,t)P_K^t ,
 \label{prl:amplitude-decomposition}
\end{equation}
where $z=(s-u)/2$.

A produced particle gives a simple pole in the collision energy
with propagator
\begin{equation}
 \begin{aligned}
 \frac1{M_\nu^2-s}&=\frac1{D_\nu(t)-z},\\
 D_\nu(t)&=M_\nu^2-M(A)^2-M(B)^2+\frac t2 .
 \end{aligned}
 \label{prl:collision-kinematics}
\end{equation}
Factorization expresses the residue through production and absorption
couplings. For the averaged reactions, the coefficient at mass and spin
$\nu$ and isospin $I$ is
\begin{equation}
 \rho_{\nu I}=\frac12\sum_{X_I\text{ at }\nu}
 \left(|g_{ABX_I}|^2+|g_{A\bar B X_I}|^2\right)\ge0 .
 \label{prl:production-residues}
\end{equation}
The couplings $g$ have the charge Clebsch--Gordan factors removed.
The angular dependence is a Gegenbauer polynomial $G_\nu(t)$
of degree $\ell_\nu$, normalized by $G_\nu(0)=1$.
The complete pole term at this mass and spin is
\begin{equation}
 \left.\mathcal A(s,t)\right|_{\nu,\,s\text{-pole}}
 =\frac{G_\nu(t)}{M_\nu^2-s}
       \sum_I\rho_{\nu I}P_I^s .
 \label{prl:pole-residue-main}
\end{equation}
The twice-subtracted dispersion relation fixes the quadratic
energy coefficient from the collision poles. Separating its
graviton contribution gives~\cite{Hillman,HalfCompleteness}
\begin{equation}
 \begin{aligned}
 \frac12\partial_z^2\mathcal A(0,t)
 &=\frac{8\pi G_N}{-t}\,\mathbf1+H(t)\\
 &=\sum_{\nu,I}\frac{\rho_{\nu I}G_\nu(t)}{D_\nu(t)^3}
                    (P_I^s+P_I^u).
 \end{aligned}
 \label{prl:production-curvature}
\end{equation}
In this graviton sum rule, $G_N$ is Newton's constant and $H(t)$
collects the terms regular at $t=0$.

We want to isolate the graviton pole in Eq.~\eqref{prl:production-curvature}
and test which collision isospins can reproduce its charge tensor
$\mathbf1$ with nonnegative weights. At fixed $t<0$ the angular
factor $G_\nu(t)$ can change the sign of a pole contribution even
though $\rho_{\nu I}\ge0$. We therefore average both sides over
small momentum transfers $t=-q^2$ with the weight~\cite{CHMRS,HaringPole}
\begin{equation}
 \langle f\rangle_Q=\frac8Q\int_0^Q dq\,q^2(1-q/Q)^7 f(-q^2).
 \label{prl:transfer-average}
\end{equation}
The normalization gives $\langle1/(-t)\rangle_Q=1$, while the
regular term obeys $\langle H\rangle_Q=O(Q^2)$. On the UV
side, the same average gives $\langle G_\nu/D_\nu^3\rangle_Q\ge0$
for every mass and spin at sufficiently small $Q$
(Supplemental Material, Eq.~\eqref{app:packet} with $b=3$).
Grouping the poles by isospin before taking $Q\to0$ gives
\begin{equation}
 \mathbf1=\sum_{I=|a-b|}^{a+b}w_I(P_I^s+P_I^u),
 \qquad w_I\ge0 .
 \label{prl:graviton-projectors}
\end{equation}
Equation~\eqref{prl:graviton-projectors} is both a dispersion
relation and an $\SU(2)$ projector expansion of the graviton identity, and for two particles of the same integer isospin $J$, the expansion
using only $I\le J$ is unique~\cite{HalfCompleteness}. 

A companion paper~\cite{RodinaChargeDensities} will show that 
$w_{J-1}<0$ for every $J\ge4$, and since the dispersion relation requires
nonnegative weights, some $I>J$ must occur. Remarkably, it can be further shown that successive collisions force an unbounded
spectrum containing at least $314/315$ (over $99.6\%$) of the integer
isospins asymptotically. We leave that analysis for future study, and next focus on what happens when an isospin gap actually exists.
 
\section{The mass window implied by a missing isospin}
\label{prl:mass-section}

Set $A=B=\chi_1$, where $\chi_1$ is a massive scalar of
isospin one. The collisions $\chi_1\chi_1$ and
$\chi_1\bar\chi_1$ can produce isospins $I=0,1,2$, but suppose isospin two is absent. We will use the resulting inequalities
between the neutral and isospin-one sum rules to bound the positions
of the first isospin-one poles, and hence the corresponding particle masses.

\subsection{Comparing neutral and charged pole sums}
Define the neutral and
isospin-one transfer projections by
\begin{equation}
 \mathcal M_0=3\mathcal A_0^t,\qquad
 \mathcal M_1=6\mathcal A_1^t .
 \label{prl:explicit-projections}
\end{equation}
Crossing makes $\mathcal M_0$ even and $\mathcal M_1$ odd in $z$.
Applying these projections to the pole term in
Eq.~\eqref{prl:pole-residue-main} defines
\begin{equation}
 \left.
 \begin{pmatrix}\mathcal M_0\\ \mathcal M_1\end{pmatrix}
 \right|_{\nu,\,s\text{-pole}}
 =\frac{G_\nu(t)}{M_\nu^2-s}
 \begin{pmatrix}E_\nu\\ W_\nu\end{pmatrix}.
 \label{prl:projected-pole-main}
\end{equation}
Projecting each $P_I^s$ onto transferred isospins zero and one
gives the two weights directly in terms of the production residues
$\rho_{\nu I}$ of Eq.~\eqref{prl:production-residues},
\begin{equation}
 \begin{aligned}
 E_\nu&=\rho_{\nu0}+3\rho_{\nu1}+5\rho_{\nu2},\\
 W_\nu&=2\rho_{\nu0}+3\rho_{\nu1}-5\rho_{\nu2}.
 \end{aligned}
 \label{prl:j2-weights}
\end{equation}
If isospin two is absent, $\rho_{\nu2}=0$, and
at each mass and spin we have
\begin{equation}
 E_\nu\le W_\nu\le2E_\nu .
 \label{prl:level-comparison}
\end{equation}

Let $B_n(t)$ denote the dispersive sum-rule coefficients~\cite{CHMRS},
normalized by $2B_n(t)\doteq[z^n]\mathcal M_0(z,t)$ for even
$n\ge4$ and $2B_n(t)\doteq[z^n]\mathcal M_1(z,t)$ for odd
$n\ge3$. Here $[z^n]$ selects a Taylor coefficient, and $\doteq$
omits terms analytic in transfer. Expanding the dispersion relations gives
\begin{equation}
 B_n(t)=\sum_\nu\frac{G_\nu(t)}{D_\nu(t)^{n+1}}
 \begin{cases}
 E_\nu,&n=4,6,\ldots,\\
 W_\nu,&n=3,5,\ldots .
 \end{cases}
 \label{prl:main-coefficient-sums}
\end{equation}
The denominators $D_\nu(t)$ and angular polynomials $G_\nu(t)$
are given in Eqs.~\eqref{prl:collision-kinematics} and~\eqref{prl:pole-residue-main} for $A=B=\chi_1$. We can therefore locate isospin-one poles using the odd
coefficients and neutral poles using the even coefficients.

\subsection{The neutral masses used for comparison}

Sequential
bounds constrain the first masses at successive
spins~\cite{BermanSequential,BermanGeiser}, and Ref.~\cite{HalfCompleteness} showed that gravity requires neutral particles of arbitrarily high spin in massless scalar scattering. We extend these results
to the massive scalar $\chi_1$ in Sec.~\ref{app:mass} of the Supplemental Material. We find that that every
even spin $\ell\ge4$ occurs in neutral exchange, with first masses satisfying
\begin{equation}
 M_0(4)<M_0(6)<M_0(8)<\cdots .
 \label{prl:neutral-masses}
\end{equation}
Here $M_0(\ell)$ is the lightest neutral spin-$\ell$ mass coupled
to $\chi_1$ and its antiparticle, and $N_0^{(\ell)}$ denotes such
a particle. We refer to these two scalar legs as the scalar pair.
The spin-four and spin-six masses will fix the two ends of the
spin-three window.

\subsection{A forced pole and its mass window}

To bound the mass $b(3)$ of the first positive-transfer pole of
$B_3$, we compare it with the known neutral poles of $B_4$ and
$B_6$. 
Each term in Eq.~\eqref{prl:main-coefficient-sums} is regular
at positive $t$, so the first pole
occurs where the infinite sum ceases to converge. Convergence of two sums limits where the third can have a pole.

For $0<x<b(3)$ and $0<y<M_0(6)$, the termwise bound in
Eq.~\eqref{app:termwise-interpolation} of the Supplemental Material
and H\"older's inequality give
\begin{equation}
 \begin{gathered}
 B_4(\xi^2)\le C\,B_3(x^2)^{2/3}B_6(y^2)^{1/3},\\
 0<\xi<\frac{2x+y}{3}.
 \end{gathered}
 \label{prl:mass-interpolation}
\end{equation}
For fixed $x,y,\xi$, the constant $C$ is independent of the
number of collision states summed. The right-hand side is finite,
so the spin-four pole of $B_4$ cannot occur at a mass
$\sqrt t<(2x+y)/3$. This implies
\begin{equation}
 M_0(4)\ge\frac{2b(3)+M_0(6)}3,
 \label{prl:endpoint-comparisons}
\end{equation}
which bounds $b(3)$ from above. For the lower endpoint, Eq.~\eqref{em:holder} keeps $B_3(t)$ finite
throughout $0<t<M_0(4)^2/4$. Its first pole therefore obeys
\begin{equation}
 \boxed{\displaystyle
 \frac{M_0(4)}2\le b(3)
 \le\frac{3M_0(4)-M_0(6)}2<M_0(4)}.
 \label{prl:window}
\end{equation}

The last inequality is strict because $M_0(6)>M_0(4)$. To
identify the spin of this pole, we can use similar inequalities to show that $B_5,B_7,\ldots$ remain regular at $t=b(3)^2$. This implies the forced pole in $B_3$ cannot have $z^5$ terms or higher, so must have a form
\begin{equation}
 \mathcal M_1(z,t)\big|_{\rm pole}
 =\frac{c_1z+c_3z^3}{b(3)^2-t}. 
\end{equation}
 A spin-$\ell$ exchange
between scalar pairs has a degree-$\ell$ residue, so this pole
requires spin three. Its mass lies in the window $\mathcal I(3)$
of Eq.~\eqref{prl:window}

We have thus obtained a first consequence of a missing isospin 2. If no particles satisfy the mass window, then isospin 2 must exist.\footnote{For example, the string-like four-scalar
amplitude of Ref.~\cite{HalfCompleteness} omits isospin two by indeed
placing spin three inside this window.}

\subsection{The windows at higher odd spin}

Missing isospin two imposes more than the spin-three window.
Repeating the comparison at higher energy orders forces
isospin-one exchange at every odd spin $\ell=5,7,\ldots$, with
\begin{equation}
 \tfrac{M_0(\ell-1)+M_0(\ell+1)}2\le
 b(\ell)\le\tfrac{3M_0(\ell+1)-M_0(\ell+3)}2.
 \label{prl:all-odd-windows}
\end{equation}
Here $b(\ell)$ is the first pole mass of the odd coefficient
$B_\ell$ for the same scalar reactions. The pole requires an
isospin-one spin-$\ell$ particle coupled to the scalar pair. A missing isospin requires
every window to be filled, even when
the spin-three window already contains a suitable particle.
The widths tend to zero as $\ell$ increases, so the charged mass
approaches the midpoint between the neighboring neutral masses
(Supplemental Material, Eq.~\eqref{app:window-width}).

To use these windows at the next step, we must show that scattering
$\chi_1$ from a different particle with arbitrary spin and mass gives the same neutral masses and therefore the same mass windows.

\section{One probe tests every missing isospin}
\label{prl:routes}

In $D\ge8$, the mass windows derived for the scalar pair also apply
when $\chi_1$ scatters from any massive boson $A_j$ of integer
isospin $j\ge1$. The positive polarization averages are constructed in
Sec.~\ref{app:targets} of the Supplemental Material.
Equation~\eqref{em:common} of the End Matter shows why every $A_j$
shares the neutral masses fixing the endpoints. Thus, if neither $\chi_1 A_j$ nor $\chi_1\bar A_j$
produces $j+1$, the scalar pair $\chi_1\bar\chi_1$ must couple to
an isospin-one particle at every odd spin $\ell\ge3$, with its
mass in the window for that spin.

Suppose even one of these windows contains no such particle.
The two collisions must then produce $j+1$ at arbitrarily high
masses. To see why, suppose instead that $j+1$ were produced at
only finitely many masses, and omit those complete mass levels
from both collision sums. Each omitted level is regular at the
$t$-channel poles, so their masses and residues are unchanged.
The remaining sums contain no $j+1$ and would therefore require
an isospin-one pole in the empty window.

Starting with $A_1=\chi_1$ gives isospin two. Taking any one of
the particles so produced as $A_2$ gives isospin three, and the
same step applies at every successive isospin. Since neutral
particles are already present, individual particles carry every
integer isospin,
\begin{equation}
 \boxed{j=0,1,2,3,\ldots .}
 \label{prl:integer-completeness}
\end{equation}
For each $j\ge2$, such particles occur at arbitrarily high masses.

\section{Sufficient conditions for completeness}
\label{prl:spectral-conditions}
A missing integer isospin requires the scalar pair to couple to an isospin-one particle in every odd-spin window, so one empty window suffices for completeness. We show several natural ways in which windows can be avoided.

\subsection{Simple spectral gaps}

\paragraph{1. A missing odd spin.}
\label{prl:route-absent}
If $\chi_1\bar\chi_1$ couples to no isospin-one particle at
one odd spin $\ell\ge3$, the corresponding window is empty.

\paragraph{2. A sufficiently heavy odd spin.}
\label{prl:route-window}
Let $M_1(\ell)$ be the lightest isospin-one spin-$\ell$ mass
coupled to $\chi_1\bar\chi_1$, or infinity if none couples.
The spin-three window is empty if
\begin{equation}
 M_1(3)>\frac{3M_0(4)-M_0(6)}2 .
 \label{prl:heavy}
\end{equation}
Since $M_0(6)>M_0(4)$, it suffices to compare just two masses,
\begin{equation}
 M_1(3)\ge M_0(4).
 \label{prl:heavy2}
\end{equation}
More generally $M_1(\ell-1)\ge M_0(\ell)$ suffices for
any even $\ell\ge4$.

\paragraph{3. A neutral spin four at the gap.}
\label{prl:route-gap}
Consider the lightest mass at which $\chi_1\bar\chi_1$ couples
to any particle of spin at least three. If this level includes a
neutral spin-four particle, then $M_1(3)\ge M_0(4)$, including
when both spins occur at that mass. Lighter states of spin zero,
one, or two are allowed.

\subsection{A heterotic string family}
\label{prl:route-string}

Compactifying the heterotic string on two circles to eight
dimensions while preserving a level-one $\SU(2)$ current algebra
gives a massless isospin-one scalar $\chi_1$ from an internal
component of the gauge field. At tree level the scalar derivation
also applies at zero external mass. At the first two massive
oscillator levels the leading neutral spins coupled to the scalar
pair are four and six, while a gauge current uses one oscillator
and lowers the maximal charged spin by one. In units
$\alpha'/4=1$, where $\alpha'$ is the string slope, this gives
\begin{equation}
 M_0(4)=1,\qquad M_0(6)=\sqrt2,\qquad
 M_1(3)\ge1>\frac{3-\sqrt2}{2}.
 \label{prl:string-example}
\end{equation}
The upper endpoint of the spin-three window is about $0.793$,
below the first coupled isospin-one spin-three level.

\subsection{A supersymmetric mass ordering}
\label{prl:route-susy}

In six-dimensional $\mathcal N=(1,0)$ supersymmetry, massless
hypermultiplet scalars have isospin one half under the unbroken
$\SU(2)_R$ that rotates the supercharges. Let $\rho_{I,\ell}(M)$
be the sum of the squared couplings of a scalar pair to mass
$M$, isospin $I$, and spin $\ell$. The four-particle
supersymmetry Ward identity gives~\cite{HuangWenSUSY}
\begin{equation}
 \rho_{0,4}(M)=\frac23\rho_{1,3}(M)
                    +\frac5{13}\rho_{1,5}(M).
 \label{prl:susy-residues}
\end{equation}
Every coupled spin three therefore has a neutral spin four at
the same mass. At the first neutral spin-four level, a spin-five
contribution would also require neutral spin six there, whereas
$M_0(6)>M_0(4)$. The spin-three contribution at that level must
be nonzero, giving
\begin{equation}
 M_1(3)=M_0(4).
 \label{prl:susy}
\end{equation}
In fact it can be shown that $M_1(\ell)=M_0(\ell+1)$ for
all odd $\ell\ge3$. This realizes the mass exclusion for an
$R$-symmetry and a half-integer scalar seed. 

\subsection{Comparison with the additional high-energy assumption}

The assumption of charge-independent leading high-energy
scattering in Ref.~\cite{Calisto2026} gives completeness in
each of the two physical channels separately. Its uniform bound
on the odd amplitude yields an additional odd moment with the
same denominator power as the even graviton sum (Supplemental Material, Eq.~\eqref{app:equal-mass-weight}),
\begin{equation}
 \lim_{Q\to0}
 \frac{\sum_\nu W_\nu\langle G_\nu/D_\nu^3\rangle_Q}
      {\sum_\nu E_\nu\langle G_\nu/D_\nu^3\rangle_Q}=0 .
 \label{prl:odd-extra-sum}
\end{equation}
If $j+1$ is absent from both collisions, then $W_\nu\ge E_\nu$
and the ratio is at least one. The contradiction explains how
this stronger ultraviolet input can exclude a missing isospin
without determining the low-lying mass ordering.

\section{Half-integer isospin and other compact connected groups}
\label{prl:group-conditions}

\subsection{Half-integer isospin}

Starting with a single scalar $\chi$ of isospin $\tfrac12$ lets us apply the same mass-window argument in steps of $\tfrac12$, covering both integer and half-integer isospins.
 In $D\ge5$, its collisions already force isospin one. Indeed, if
neither $\chi\chi$ nor $\chi\bar\chi$ produced $j=1$, the
mass-window argument would require a spin-three particle of
$j=1$ coupled to $\chi\bar\chi$. That coupling would allow
$\chi\bar\chi$ to produce the very isospin assumed missing.
This first step requires no mass exclusion. Scattering $\chi$ from the first $j=1$ particle gives
$j=\tfrac32$, then $j=2$, and so on through every $\SU(2)$
representation.

\subsection{From $\SU(3)$ to general compact groups}

For $\SU(3)$, let $\phi$ be a scalar in the defining representation
$\mathbf3$, and write $(p,q)$ for the two nonnegative integers
labeling an irreducible representation. If scattering $\phi$ from
a particle in $(p,q)$ fails to produce $(p+1,q)$, the pole
comparison again requires an exchanged particle at every odd spin
$\ell\ge3$. The mass windows are given by Eqs.~\eqref{prl:window}
and~\eqref{prl:all-odd-windows}, with $M_0(\ell)$ now the first
$\SU(3)$ singlet spin-$\ell$ mass coupled to $\phi\bar\phi$.
In $D\ge8$ these endpoints are the same for every $(p,q)$.

The exchanged particle must couple to $\phi\bar\phi$, and the
decomposition
\[
 \mathbf3\otimes\overline{\mathbf3}=\mathbf1\oplus\mathbf8
\]
shows that either a singlet or an octet can fill each window.
If, at any one odd spin, neither representation contains a particle
in the window coupled to $\phi\bar\phi$, then scattering $\phi$
from $(p,q)$ must produce $(p+1,q)$. Scattering $\bar\phi$ from
the same particle similarly forces $(p,q+1)$. At the first step,
$\phi\phi$ must therefore produce a $\mathbf6$ and $\phi\bar\phi$
an $\mathbf8$. Repeating the two steps reaches every pair $(p,q)$,
with each newly required representation appearing at arbitrarily
high masses.

In general, for any compact connected group, let $\mu$ be the
highest weight of the scalar and $\lambda$ that of the particle
it strikes. If one odd-spin window is empty in every representation
coupled to the scalar pair, the collision must produce the
representation of highest weight $\lambda+\mu$. Completeness
follows if the scalar seeds satisfying this condition and their
antiparticles generate every allowed highest weight by addition.

\section{Outlook}
\label{prl:outlook}

We used gravitational scattering to constrain which charge
representations occur on individual particles. For $\SU(2)$,
the graviton sum rule rules out a bounded integer-isospin spectrum
once a massive boson of integer isospin $j\ge4$ is present.
Here we investigated what happens at a gap. If an isospin-one
scalar scatters from isospin $j$ and $j+1$ is missing, isospin-one
particles must occur at every odd spin $\ell\ge3$, in mass windows
that narrow as the spin increases. One empty window then forces
every integer isospin to occur. A companion paper~\cite{RodinaChargeDensities} will study how
frequent the gaps can be. On the unbounded $\SU(2)$ branch, at
most one in 315 integer isospins can be missing on average
asymptotically. The same analysis gives a density bound for $\SU(3)$.

Further tests could come from scattering the particles that fill the windows, or from other combinations of sum rules or null constraints. If such tests eventually force the missing isospins at every step, the mass
condition would drop out. One could
then derive a one-particle form of the completeness conjecture from
standard flat-space $S$-matrix assumptions and weak gravity. If
further input cannot be avoided, the approach we developed can identify which
spectrum constraints are needed, and
suggest looking for further symmetries or dynamics that enforce them.

\medskip
\noindent\emph{Acknowledgments.} LR is supported by the National Natural Science Foundation of China General Program No.~12475070 and the Beijing Natural Science Foundation International Scientist Project No.~IS24014.

\bibliography{references}

\clearpage
\section*{End Matter}
\setcounter{section}{0}
\setcounter{equation}{0}
\renewcommand{\thesection}{E\arabic{section}}
\renewcommand{\theequation}{E\arabic{equation}}
\renewcommand{\theHsection}{endmatter.\arabic{section}}
\renewcommand{\theHequation}{endmatter.\arabic{equation}}

\section{How the collision poles fix the charged mass}
\label{em:window}

Consider first the scalar reactions $\chi_1\chi_1$ and
$\chi_1\bar\chi_1$. If neither produces isospin two, their
neutral and isospin-one transfer amplitudes sample the same
collision states. To locate a transferred particle we need to know
where the sum over these states can diverge. At order $n$ in the
centered energy $z=(s-u)/2$, the relevant sum is
\begin{equation}
 B_n(t)=\sum_\nu
 \frac{U_{\nu n}G_\nu(t)}{D_\nu(t)^{n+1}},
 \qquad
 U_{\nu n}=\begin{cases}E_\nu,&n\ \text{even},\\
                           W_\nu,&n\ \text{odd}.
          \end{cases}
 \label{em:B}
\end{equation}
Here $\nu$ labels the collision mass $M_\nu$ and spin $\ell_\nu$,
$G_\nu$ is the normalized angular polynomial, and
$D_\nu(t)=M_\nu^2-2M(\chi_1)^2+t/2$. The even orders start at
four and the odd orders at three. The charge projection gives
$E_\nu\le W_\nu\le2E_\nu$ separately at each mass and spin.
This lets us compare sums at consecutive orders even though they
describe particles exchanged in different isospins.

Write $m_n$ for the first pole mass of $B_n$. Above the collision
threshold each retained term in Eq.~\eqref{em:B} is regular and
nonnegative at positive $t$. Write $A_\nu=D_\nu(0)$ and let $A_*>0$ be a
lower bound on the retained $A_\nu$. The averaged graviton relation
controls states of small spin per unit mass, while the convergent
fourth-order sum at small positive $t$ controls the rest. Together they give
\begin{equation}
 \sum_\nu E_\nu A_\nu^{-3-\delta}<\infty,\qquad \delta>0.
 \label{em:forward-orders}
\end{equation}
To locate the first pole, set $y=t/(2A_*+t)$. After dividing out
$(1-y)^{n+1}$, the pole sum has nonnegative Taylor coefficients
in $y$. Its first finite convergence boundary at positive $t$ is
therefore singular. The tree-level dispersion relation identifies
that singularity with a transfer pole. Each individual collision
term is regular there, so the pole comes from the infinite sum.
To see why two orders cannot have the same
first mass, keep collision levels with $D_\nu(0)\ge\Lambda^2$,
and denote that sum by $B_n^\Lambda$. For $3\le n<q$,
\begin{equation}
 B_n^\Lambda(t)\ge
 \tfrac12\Lambda^{2(q-n)}B_q^\Lambda(t).
 \label{em:tail}
\end{equation}
Increasing $\Lambda$ removes only finitely many complete collision
levels. Each is regular at the transferred pole, so neither pole
residue changes. If $B_n$ had no earlier pole, its residue at $t=m_q^2$
(zero if regular there) would have to be at least
$\tfrac12\Lambda^{2(q-n)}$ times the positive residue of $B_q$
for every $\Lambda$. Since the residue is finite, $m_n<m_q$ whenever $m_q$ is finite.
The neutral tower supplies finite poles at every even order $q\ge4$,
so in particular the first odd pole lies below the spin-four mass. At this pole every higher odd
coefficient is regular, so the odd residue has a cubic term and
no higher power. Between scalar pairs its highest power gives the
spin of the exchanged particle. This identifies spin three even
if lower spins share its mass.

To determine both endpoints, set $x=\sqrt t$ and write
\begin{equation}
 L_p(x)=\sum_\nu h_{\nu,p}(x),\qquad
 h_{\nu,p}(x)=\frac{E_\nu}{M_\nu^{2p+2}}e^{2x\ell_\nu/M_\nu}.
 \label{em:L}
\end{equation}
Let $F_p^E$ denote the sum in Eq.~\eqref{em:B} with weight
$E_\nu$ and denominator power $p+1$, for real $p>2$. The angular
polynomial is an average of positive powers at $t=x^2>0$. Its
largest contribution grows as $e^{2x\ell_\nu/M_\nu}$ at large
collision mass. Keeping a fixed angular interval near the maximum
gives the lower bound below, while the maximum bounds the whole
integral from above. For any $0<\delta<1$ there are positive
constants $c,C$ independent of the number of collision states such that
\begin{equation}
 c L_p((1-\delta)x)\le F_p^E(x^2)\le C L_p((1+\delta)x).
 \label{em:convergence-squeeze}
\end{equation}
Since $\delta$ can be arbitrarily small, the two sums have the
same open interval of convergence.
At odd orders $E_\nu\le W_\nu\le 2E_\nu$ preserves this interval.
At orders three, four and six its upper boundaries in $x$ are
$b(3),M_0(4),M_0(6)$, respectively. These are masses because
$x=\sqrt t$.

The same collision state contributes to all three sums. Its
order-four term is the weighted geometric mean
\[
 h_{\nu,4}\!\left(\frac{2x+y}{3}\right)
 =h_{\nu,3}(x)^{2/3}h_{\nu,6}(y)^{1/3}.
\]
Summing and applying H\"older's inequality gives the first line
below. For the second, choose $0<\epsilon<1$ and interpolate to
order three between orders $2+\epsilon$ and four.
\begin{align}
 L_4\bigl((2x+y)/3\bigr)&\le L_3(x)^{2/3}L_6(y)^{1/3},
 \nonumber\\
 L_3(\theta x)&\le L_{2+\epsilon}(0)^{1-\theta}L_4(x)^\theta,
 \quad \theta=\frac{1-\epsilon}{2-\epsilon}.
 \label{em:holder}
\end{align}
In the first line the right side is finite for $x<b(3)$ and
$y<M_0(6)$. Taking $x\uparrow b(3)$ and $y\uparrow M_0(6)$ gives
$2b(3)+M_0(6)\le3M_0(4)$. In the second line
$L_{2+\epsilon}(0)$ is finite by Eq.~\eqref{em:forward-orders}, since $A_\nu/M_\nu^2\to1$.
Hence $L_3(\theta x)$ converges for every $x<M_0(4)$.
Sending $x\uparrow M_0(4)$ and then $\epsilon\downarrow0$
gives $2b(3)\ge M_0(4)$. Together these bounds put the charged
spin-three pole in the interval
\begin{equation}
 \frac{M_0(4)}2\le b(3)\le
 \frac{3M_0(4)-M_0(6)}2<M_0(4).
 \label{em:interval}
\end{equation}
At higher odd orders the same geometric-mean bound applies
between neighboring orders. The window width is half the
difference of two successive neutral mass spacings. These
spacings are positive and nonincreasing, so the widths tend
to zero.

\section{Why successive collisions use the same window}
\label{em:shared}

A collision can first produce isospin $j$ on a particle $A_j$
with spin. To apply the mass test to $\chi_1 A_j$, we must still
identify the physical spin at the pole, and the masses setting
the window must agree with those measured in $\chi_1\bar\chi_1$.
The charge comparison itself requires only isospin addition. When
$j+1$ is missing, it gives $E_\nu\le W_\nu\le(j+1)E_\nu$ at
each level. The constant $j+1$ changes neither the pole ordering
nor the convergence boundaries.

For a spinning particle, an individual polarization can suppress
the leading power of energy in a transferred residue. In $D\ge8$
every massive bosonic representation has a polarization that
transforms as a scalar when the momenta are restricted to a common
five-dimensional subspace. Rotating these components gives control
of the sum over physical polarizations. For a polarization average
$K$, the elastic residue at a collision level $\nu$ takes the form
\begin{equation}
 R_\nu(\cos\theta)=\sum_{L\ge0}r_{\nu L}G_L(\cos\theta),\qquad r_{\nu L}\ge0,
 \label{em:positive-polarized-harmonics}
\end{equation}
where $\theta$ is the scattering angle and $G_L(1)=1$.
The weights are squared norms of angular components of the
production coupling, also in the crossed collision. To measure the
spin, we use a finite family of such averages whose contractions
span the polarization components of the vertex on the mass interval
of interest. If the highest spin at a pole is $n$, at least one
average thus retains its leading coefficient,
\begin{equation}
 [z^n]\operatorname*{Res}_{t=M^2}\mathcal M_K^{AC}(z,t)\ne0 .
 \label{em:spin-detection}
\end{equation}
Here $\mathcal M_K^{AC}$ denotes $\chi_1 A\to\chi_1 C$ with
that contraction, including $C=A$ for elastic scattering. The
averages are independent of $z$ and analytic in $t$ on the
interval, so they can be used in the same pole comparison.

Fix even $n\ge4$, let $m=M_0(n)$, and choose the neutral particle
$N$ at this mass along the $\chi_1\bar\chi_1$ coupling vector if
several states are degenerate. The graviton couples to both $N$ and $A_j$, so their elastic
scattering has a graviton pole. For scalar components of both
particles in a common subspace, its sum rule requires a nonzero production coupling to
some $C_j$. The two three-particle vertices give a pole at
$t=m^2$ in $\chi_1A_j\to\chi_1C_j$. Since $N$ is neutral, $C_j$ carries the same isospin as $A_j$
even when their spins or masses differ. By the neutral mass ordering,
no higher even spin coupled to the scalar pair occurs at $m$.
Equation~\eqref{em:spin-detection} therefore detects the $z^n$ residue.

To test how light this transition pole can be, compare it with
the elastic reactions of $\chi_1$ with $A_j$ and $C_j$. At each
collision mass squared $\mu$ and angular degree $L$, write
$g_A,g_C$ for the two vectors of production couplings, including
degenerate states. A common polarization average on the two
species gives transition weight $\langle g_A,g_C\rangle$ and
elastic weights $\|g_A\|^2,\|g_C\|^2$. Let $m_A,m_C$ be the first
neutral spin-$n$ masses in the respective elastic amplitudes.
Define the weighted couplings
$h_i=g_i\,e^{x_iL/\sqrt\mu}/\mu^{(n+1)/2}$, with $i=A,C$.
The elastic sums $\sum_{\mu,L}\|h_i\|^2$ converge for
$0<x_i<m_i$. For unequal target masses the transition angle has
cosine $1+(t+\delta_\mu)/(2k_Ak_C)$, where $k_i\sim\sqrt\mu/2$
is the collision momentum and the mass-dependent shift
$\delta_\mu$ tends to zero. Thus for $2r<x_A+x_C$ the product
$e^{(x_A+x_C)L/\sqrt\mu}$ bounds the angular growth on
$|t|\le r^2$ at large $\mu$. Each finite collision level, with
all its angular components included, is regular on the disk after
the usual low-pole subtraction. Up to a constant independent of
the number of levels, the absolute sum for the transition's
$z^n$ coefficient is then bounded by
\begin{equation}
 \sum_{\mu,L}|\langle h_A,h_C\rangle|
 \le\left(\sum_{\mu,L}\|h_A\|^2
          \sum_{\mu,L}\|h_C\|^2\right)^{1/2}<\infty .
 \label{em:CS}
\end{equation}
Cauchy--Schwarz gives the inequality, and uniform convergence
makes the transition's $z^n$ coefficient analytic on the disk.
Taking $x_A\uparrow m_A$
and $x_C\uparrow m_C$ puts the known pole at $m$ at or above
$(m_A+m_C)/2$. Also, both elastic masses are at least $m$,
since a neutral exchange in either reaction must couple to
$\chi_1\bar\chi_1$. For example, if $m_A>m$, choose $x_A=m+2\epsilon<m_A$ and
$x_C=m-\epsilon$ with $\epsilon>0$ small. Then $(x_A+x_C)/2=m+\epsilon/2>m$,
so the transition would be regular at its known pole. The same
argument with $A$ and $C$ interchanged excludes $m_C>m$. Hence
\begin{equation}
 \frac{m_A+m_C}{2}\le m\le\min(m_A,m_C),
 \qquad m_A=m_C=m.
 \label{em:common}
\end{equation}
Thus the same scalar-pair masses enter the windows each time a new
particle is scattered.

The same argument tests whether production can end at a finite
mass. If $j+1$ occurred at only finitely
many collision masses, remove those complete levels from
$\chi_1A_j$ and its crossed reaction. Their residues are analytic
at the transferred poles, as in Eq.~\eqref{em:tail}. The remaining
levels still obey the missing-isospin comparison and would require
a particle in the empty window. Therefore each forced successor
$j+1$ occurs at unbounded production masses across the two
collision channels.

\clearpage
\section*{Supplemental Material}
\setcounter{section}{0}
\setcounter{equation}{0}
\renewcommand{\thesection}{S\arabic{section}}
\renewcommand{\theequation}{S\arabic{equation}}
\renewcommand{\theHsection}{supplement.\arabic{section}}
\renewcommand{\theHequation}{supplement.\arabic{equation}}

\section{A positive average of every production pole}\label{app:positive}
We prove that the transfer average in Eq.~\eqref{prl:transfer-average}
assigns a nonnegative coefficient to every produced mass and spin,
and justify taking its forward limit after summing the poles.

For each external pair, choose a collision cutoff above the
two-particle threshold and subtract the finitely many lower
$s$- and $u$-channel pole terms before expanding in $z$. At
generic $z$ these terms carry no $t$-channel pole residue.
Expanding first could instead introduce kinematic singularities
where a low collision denominator vanishes. Every retained pole
has $A_\nu=D_\nu(0)>0$ and nonzero collision momentum. Write $R_\nu$ for twice that
momentum, so
$G_\nu(t)=G_{\ell_\nu}^{(d)}(1+2t/R_\nu^2)$, with
$G_\ell^{(d)}(1)=1$. We use the assumed dispersion identity under
the transfer integral. If $R_\nu^{s,u}$ denote its residue tensors,
\begin{equation}
 \left\langle\tfrac12\partial_z^2\mathcal A_>\right\rangle_Q
 =\sum_\nu\left\langle
 \frac{R_\nu^s(t)}{(D_\nu-z)^3}
 +\frac{R_\nu^u(t)}{(D_\nu+z)^3}\right\rangle_Q .
 \label{prl:dispersion}
\end{equation}
Here $\mathcal A_>$ is the pole-subtracted amplitude just described.

To establish the sign uniformly in spin, first take $d=5$ and
suppress $\nu$. For denominator power $b=3$ or $5$, define
\begin{equation}
 f_b(q)=\frac{(1-q/Q)_+^{b+4}}
 {(1-q^2/R^2)^{1/2}(1-q^2/(2A))^b},
 \label{app:radial}
\end{equation}
where $Q<\min(R,\sqrt{2A})$, $x_+=\max(x,0)$, and
$f_b=0$ for $q\ge Q$.
This function has $(-1)^k f_b^{(k)}\ge0$ for $k\le4$.
One checks the signs by factoring the denominators into linear
factors. The factors $(1+cq)^{-P}$ already have alternating
derivatives. Combining the remaining factors by Feynman
parameters reduces the check to
$y^m(1-cQ+cQy)^{-P}$, where $y=1-q/Q$, $m=b+4$,
$P=b+1/2$, and $cQ<1$. Its first four $y$ derivatives have
positive coefficients because $m-P-k+1\ge1/2$ for $k\le4$.
Products and positive parameter integrals preserve the signs.

The first three derivatives vanish at $Q$. Hence
\[
 f_b(q)=\frac16\int_0^Q f_b^{(4)}(v)(v-q)_+^3\,dv.
\]
The kernels $(v-q)_+^3$ are positive definite on four-dimensional
Euclidean space~\cite{Wendland}. Their restriction to a
three-sphere has nonnegative spherical-harmonic
coefficients~\cite{Schoenberg}. On a sphere of radius $R/2$,
the chord length satisfies $x=1-2q^2/R^2$. Substituting in
the angular coefficient cancels the square-root factor in
Eq.~\eqref{app:radial} and proves
\begin{equation}
 \int_0^Q\!dq\,
 \frac{q^2(1-q/Q)^{b+4}}{(A-q^2/2)^b}
 G_\ell^{(5)}(1-2q^2/R^2)\ge0.
 \label{app:packet}
\end{equation}
For $b=3$ this is precisely the required kernel, apart from
the positive normalization $8/Q$. For $d\ge5$, the
Gegenbauer connection formula expresses each normalized
$G_\ell^{(d)}$ as a positive combination of the
$G_{\ell-2k}^{(5)}$~\cite{GegenbauerConnection}.
The cutoff bounds $A$ and $R$ away from zero, so one $Q$
works at every retained mass and spin. The case $b=5$
will control the fourth energy coefficient.

Now group the averaged poles by collision isospin,
\begin{equation}
 c_I(Q)=\sum_\nu\rho_{\nu I}
 \left\langle\frac{G_\nu}{D_\nu^3}\right\rangle_Q\ge0.
 \label{prl:coeff}
\end{equation}
Taking the charge trace of the averaged graviton equation gives
\[
 2\sum_I(2I+1)c_I(Q)
 =8\pi G_N(2a+1)(2b+1)+O(Q^2).
\]
Since each $c_I(Q)$ is nonnegative, the trace bounds each one separately.
There are only finitely many allowed $I$, so we can take a common
subsequence $Q_k\downarrow0$ along which all the coefficients converge.
Taking this limit in the full charge equation gives
\[
 w_I=\lim_{k\to\infty}\frac{c_I(Q_k)}{8\pi G_N}\ge0,
 \qquad
 \sum_I w_I(P_I^s+P_I^u)=\mathbf1 .
\]
This proves Eq.~\eqref{prl:graviton-projectors}. Each $c_I(Q_k)$
already contains the full sum over collision poles.

\section{From production weights to the mass window}\label{app:mass}
We prove that a missing collision isospin fixes the spins and
masses of the first charged poles. The steps are to compare
the neutral and charged production coefficients, identify
their convergence boundaries with physical poles, and apply
H\"older's inequality to those boundaries. The massive collision
denominators of Eq.~\eqref{prl:collision-kinematics} are kept
throughout. This extends the scalar sequential bounds
of Refs.~\cite{BermanSequential,BermanGeiser} to the
representation comparison needed here.

\paragraph{The comparison for an arbitrary isospin.}
To extend Eq.~\eqref{prl:level-comparison}, let $F_{mn}$ be
the mean of the elastic $\chi_1A_j$ and $\chi_1\bar A_j$
amplitudes with unchanged incoming charges $m=-1,0,1$ and
$n=-j,\ldots,j$. The neutral
and isospin-one contractions are
\begin{equation}
 \mathcal M_0=\sum_{m,n}F_{mn},\qquad
 \mathcal M_1=-3\sum_{m,n}mnF_{mn}.
 \label{prl:projections}
\end{equation}
At each produced mass and spin, write the positive residue
matrix as $S=\sum_I\rho_I P_I^s$ and $e_I=\Tr(P_I^sS)$.
Then $E=\Tr S$ and $W=-\Tr[(\mathbf T_1\cdot\mathbf T_2)S]$,
where $\mathbf T_i$ are the isospin generators on particle $i$.
The operator $-\mathbf T_1\cdot\mathbf T_2$ has eigenvalue
$[2+j(j+1)-I(I+1)]/2$, giving
\begin{equation}
 \begin{aligned}
 E&=e_{j-1}+e_j+e_{j+1},\\
 W&=(j+1)e_{j-1}+e_j-je_{j+1}.
 \end{aligned}
 \label{prl:self-bound}
\end{equation}
Thus absence of $j+1$ gives $E\le W\le(j+1)E$ separately
at every mass and spin. For $j=1$, the same calculation can be
made by changing the order in which the four isospins are coupled.
In the projector convention of Eq.~\eqref{prl:amplitude-decomposition},
the $\SU(2)$ recoupling coefficients $C^{st}_{KI}$ obey
\begin{equation}
 P_I^s=\sum_K C^{st}_{KI}P_K^t,\qquad
 P_I^u=\sum_K(-1)^K C^{st}_{KI}P_K^t .
 \label{prl:projector-recoupling}
\end{equation}
The neutral and isospin-one rows of this matrix for $I=0,1,2$ are
\[
 \begin{pmatrix}
 1/3&1&5/3\\ 1/3&1/2&-5/6
 \end{pmatrix}.
\]
Multiplying the first row by three and the second by six gives the
normalizations of Eq.~\eqref{prl:explicit-projections}. Absorbing
the multiplicities $2I+1$ into $e_{\nu I}$ then gives
Eq.~\eqref{prl:j2-weights}.

\paragraph{Continuing the positive sums to a physical pole.}
We must justify using the production series at $t>0$, beyond
the physical scattering region. With $A_\nu=D_\nu(0)\ge A_*>0$
above the fixed collision cutoff, define
\begin{equation}
 F_p^U(t)=\sum_\nu U_\nu G_\nu(t)D_\nu(t)^{-p-1},\qquad p>2.
 \label{prl:production-sums}
\end{equation}
Here $U=E$ or $W$. At integer orders these give the $B_n$ of
Eq.~\eqref{prl:main-coefficient-sums}. For positive $t$,
$G_\nu(t)>0$ and the missing-isospin comparison makes
$F_p^E$ and $F_p^W$ converge on the same interval.

First we establish convergence at the fourth order. With the
same finite collision-pole subtraction, define
$C(z,t)=\tfrac12\partial_z^2\mathcal M_0(z,t)$ and
\[
 \Delta_h C(t)=\frac{C(h,t)+C(-h,t)-2C(0,t)}{24h^2}.
\]
This difference removes the $z$-independent graviton term.
The remaining physical function is regular at $t=0$, since
massless exchanges have spin at most two. Its pole kernel is
\[
 \begin{aligned}
 K_h(a)&=\frac{(a-h)^{-3}+(a+h)^{-3}-2a^{-3}}{12h^2}\\
 &=\int_{-1}^{1}\frac{1-|v|}{(a+hv)^5}\,dv .
 \end{aligned}
\]
Here $a$ denotes a positive collision denominator. For
$0<h<A_*/2$, convexity gives $K_h(A_\nu)\ge A_\nu^{-5}$.
For denominator power five, use the positive average
\[
 \begin{aligned}
 T_9[f](Q)&=\frac{10}{Q}\int_0^Q q^2(1-q/Q)^9f(-q^2)\,dq\\
 &=\frac{90}{Q^{10}}\int_0^Q(Q-v)v^8\langle f\rangle_v\,dv .
 \end{aligned}
\]
The second line expresses it in terms of the assumed transfer
average. The dispersion relation becomes
\[
 T_9[\Delta_h C]=\sum_\nu E_\nu T_9[G_\nu K_h(D_\nu)].
\]
Since $T_9[1]=Q^2/66$, positivity and Fatou's lemma give
\[
 \begin{aligned}
 \sum_\nu E_\nu A_\nu^{-5}
 &\le\sum_\nu E_\nu K_h(A_\nu)\\
 &\le\liminf_{Q\to0}\frac{66}{Q^2}T_9[\Delta_h C](Q)\\
 &=\Delta_h C(0)<\infty .
 \end{aligned}
\]
This finite moment dominates the pole sum as $h\to0$ at small
negative transfer, where $|G_\nu(t)|\le1$.
It gives the averaged fourth-order identity. The exact inversion
\[
 \frac{d^8}{dQ^8}\bigl[Q^8\langle f\rangle_Q\bigr]
 =8\,7!\,Q^2 f(-Q^2)
\]
then gives the pointwise identity there. Here inversion acts on
the equality of continuous averaged functions, after convergence
has been established.

To continue through $t=0$, set $t(y)=2A_*y/(1-y)$ and write
\[
 f_\nu(y)=\frac{E_\nu
 G_{\ell_\nu}^{(d)}\!\left(1+\frac{4A_*y}{R_\nu^2(1-y)}\right)}
 {[A_\nu-(A_\nu-A_*)y]^5}.
\]
For $y<0$ their sum is the analytic physical fourth coefficient
$H(y)=B_4(t(y))/(1-y)^5$. Each $f_\nu$ has nonnegative
Taylor coefficients at zero. On a small negative interval,
$|f_\nu^{(k)}(y)|\le f_\nu^{(k)}(0)$: Gegenbauer derivatives
are bounded by their forward values, as are the derivatives
of the denominator and of $y/(1-y)$.
Starting with the finite zeroth moment, Fatou's lemma gives
successively
\[
 \begin{aligned}
 \sum_\nu f_\nu^{(k+1)}(0)
 &\le\lim_{h\downarrow0}\sum_\nu
 \frac{f_\nu^{(k)}(0)-f_\nu^{(k)}(-h)}h\\
 &=H^{(k+1)}(0).
 \end{aligned}
\]
The quotients are nonnegative. Once each derivative sum is
finite, the same domination bound gives equality with the
physical derivative and justifies the next step.
Cauchy's estimate now yields
$\sum_\nu f_\nu^{(k)}(0)/k!\le Cr^{-k}$ for some $r>0$.
Summing the nonnegative Taylor series proves
$F_4^E(t_*)<\infty$ at some $t_*>0$~\cite{Martin}.

For orders closer to two, put
$\beta_\nu=\sqrt{\ell_\nu(\ell_\nu+d-3)}/R_\nu$.
The forward derivative bound gives $G_\nu(-q^2)\ge1/2$
when $q\beta_\nu\le c_1$ for a fixed small $c_1>0$.
Thus, writing
$\kappa_\nu(Q)=\langle G_\nu/D_\nu^3\rangle_Q\ge0$,
\[
 \begin{aligned}
 \kappa_\nu(Q)&\ge\frac{Q^2}{90A_\nu^3}
 \quad(Q\beta_\nu\le c_1),\\
 \int_0^{Q_0}\kappa_\nu(Q)\,dQ
 &\ge\frac{\min(Q_0,c_1/\beta_\nu)^3}{270A_\nu^3}.
 \end{aligned}
\]
Integrating the bounded averaged curvature over $Q$ gives the
first bound below. The positive Gegenbauer integral at $t_*$
gives the second, for some fixed $c>0$:
\[
 \sum_\nu\frac{E_\nu A_\nu^{-3}}{(1+Q_0\beta_\nu)^3}<\infty,
 \qquad
 \sum_\nu E_\nu A_\nu^{-5}e^{c\beta_\nu}<\infty .
\]
For $0<\delta<2$, split the states according to
$(1+Q_0\beta_\nu)^3\le(A_\nu/A_*)^\delta$ or its reverse.
On the first set $A_\nu^{-\delta}$ is bounded by a constant
times $(1+Q_0\beta_\nu)^{-3}$, while on the second
$A_\nu^{2-\delta}$ is bounded by a constant times
$e^{c\beta_\nu}$. Combining the two estimates gives
Eq.~\eqref{em:forward-orders} of the End Matter. For $\delta\ge2$ the
finite $A_\nu^{-5}$ moment suffices. H\"older interpolation with the
exponentially weighted sum gives an initial positive convergence
interval for every $p>2$. Pringsheim's theorem applied in $y$
then gives the first singularity used in Sec.~\ref{em:window}.

\paragraph{Why a neutral higher-spin tower is required.}
We next show that the even orders have finite first poles.
If $\beta_\nu$ were bounded, the preceding estimates would
make $\sum E_\nu A_\nu^{-3}$ finite. Dominated convergence
would then make the averaged curvature vanish as $Q^2$,
contradicting its nonzero graviton term. The produced spins
are therefore unbounded.

Suppose nevertheless that neutral transfer residues had degree
at most $L$. At $K+1$ distinct negative energies $s_i$, define
\[
 \mathcal D_K f=\sum_{i=0}^K\omega_i f(s_i),\qquad
 \omega_i=\prod_{j\ne i}(s_i-s_j)^{-1}.
\]
Take $K>\max(L,3)$ even. This divided difference annihilates
polynomials of degree below $K$ and sends $(M^2-s)^{-1}$ to $\prod_i(M^2-s_i)^{-1}$.
It removes every transfer-pole residue under the proposed spin
bound. The preceding continuation argument then extends its
positive pole sum to all $t>0$:
\begin{equation}
 \begin{split}
 \mathcal D_K\mathcal M_0(t)
 =\sum_\nu E_\nu G_\nu(t)
 \bigg[&\prod_{i=0}^{K}\frac1{M_\nu^2-s_i}\\
       +&\prod_{i=0}^{K}\frac1{M_\nu^2-u_i}\bigg].
 \end{split}
 \label{app:divided}
\end{equation}
Here $u_i=2M(A)^2+2M(B)^2-s_i-t$. Above one fixed collision
cutoff both products are positive. A single produced spin
$\ell$ gives a lower bound $c_\ell t^\ell$ at large $t$,
because the first product is independent of $t$.

The crossed dispersion relation for $A\bar A\to B\bar B$
gives an incompatible upper bound. At each fixed $s_i$, the
high-mass crossed angle is physical. Factorization bounds its
right-pole residue $r_\nu(s_i)$ by the diagonal forward weights:
\[
 \begin{gathered}
 |r_\nu(s_i)|\le C_{AB}\sqrt{E_\nu^{A\bar A}E_\nu^{B\bar B}},\\
 \sum_\nu\frac{|r_\nu(s_i)|}{(M_\nu^2)^{N+1}}<\infty
 \quad(N>2).
 \end{gathered}
\]
Here $C_{AB}$ is the fixed normalization factor of the neutral
color contraction. The convergent sum follows from
Cauchy--Schwarz and Eq.~\eqref{em:forward-orders}.
Thus finitely many additional
subtractions make the right-pole sums absolute, and
$\mathcal D_K$ cancels their degree-$L$ residues term by term.
The left poles lie at
$\tau_{\nu i}=2M(A)^2+2M(B)^2-s_i-M_\nu^2<0$ above the
cutoff. Their $N$-subtracted kernels satisfy
\[
 \left|\frac{t^N}{\tau_{\nu i}^{N}(\tau_{\nu i}-t)}\right|
 \le\frac{t^N}{|\tau_{\nu i}|^{N+1}},\qquad t\ge0.
\]
Their residues are bounded by the $AB$ forward weights, so
the same moments bound the remaining sum by $C(1+t)^N$.
Increase this fixed $N$ to include the subtraction polynomial
and finitely many removed terms. Equation~\eqref{app:divided}
contradicts that bound for any produced spin $\ell>N$.
Neutral transfer spins are consequently unbounded, so arbitrarily
high even coefficients have finite first poles. Comparing their
positive summands gives a finite boundary at every lower even
order $n\ge4$ as well. When $j+1$ is missing,
Eq.~\eqref{prl:self-bound} gives the same result at odd orders
$n\ge3$.

For arbitrary integer orders $3\le n<q$, the cutoff argument of
Eq.~\eqref{em:tail} gives, when $j+1$ is missing,
\begin{equation}
 B_n^\Lambda(t)\ge c\Lambda^{2(q-n)} B_q^\Lambda(t),
 \qquad c=1/(j+1).
 \label{prl:tail-bound}
\end{equation}
For two even orders one can take $c=1$ without any missing-isospin
assumption. A common first mass would require the same inequality
between two finite pole residues for every $\Lambda$, as shown in
Sec.~\ref{em:window} of the End Matter. Thus $B_n$ has a pole
before the first pole of $B_q$ whenever the latter exists.

Write $a(k)$ for the first neutral pole mass at even order
$k$. We obtain $a(4)<a(6)<\cdots$ and, with a missing isospin,
$b(3)<a(4)<b(5)<a(6)<\cdots$. At the first order-$n$ pole,
every higher coefficient of the same crossing parity is
regular. Its residue has degree exactly $n$, identifying
physical spin $n$ by scalar factorization. Conversely, a
spin-$n$ residue at an earlier mass would contribute to some
order at least $n$, contradicting the ordering. Thus $a(k)$
is the first neutral spin-$k$ mass, including degeneracies.

\paragraph{The angular estimate needed for mass interpolation.}
We now compare different orders at different transfer values.
Define their convergence boundary in mass units by
\begin{equation}
 r(p)=\sup\{x\ge0:F_p^E(x^2)<\infty\},\qquad p>2.
 \label{app:convergence-boundary}
\end{equation}
At even integers $r(k)=a(k)$, while a missing isospin gives
$r(n)=b(n)$ at odd integers. For noninteger $p$ no particle
spin is assigned to this auxiliary boundary.

The positive integral representation of the normalized
Gegenbauer polynomial averages
$(\cosh\eta+u\sinh\eta)^\ell$ over $-1\le u\le1$.
Keeping a fixed interval near its largest value gives
\begin{equation}
 c_\epsilon e^{(1-\epsilon)\ell\eta}
 \le G_\ell(\cosh\eta)\le e^{\ell\eta},
 \qquad c_\epsilon>0,\quad 0<\epsilon<1.
 \label{app:angular-exponential-bound}
\end{equation}
The constants are uniform in spin and $\eta$. In the pole sum,
$G_\nu(x^2)=G_{\ell_\nu}^{(d)}(\cosh\eta_\nu)$ with
$\eta_\nu=2\operatorname{arsinh}(x/R_\nu)$.
At large collision mass, $R_\nu/M_\nu\to1$ and
$D_\nu(x^2)/M_\nu^2\to1$.
Substitution in the angular bound gives Eq.~\eqref{em:convergence-squeeze}
of the End Matter for the sum $L_p$ defined in Eq.~\eqref{em:L}.
The constants absorb finitely many lower levels.

For the main-text inequality, choose
$\xi<(2x+y)/3$. The same angular bounds and bounded collision
denominator ratios give, first on finite partial sums,
\begin{equation}
 \begin{aligned}
 B_4(\xi^2)&\le C\sum_\nu
 \left[\frac{W_\nu G_\nu(x^2)}{D_\nu(x^2)^4}\right]^{2/3}
 \times
 \left[\frac{E_\nu G_\nu(y^2)}{D_\nu(y^2)^7}\right]^{1/3}.
 \end{aligned}
 \label{app:termwise-interpolation}
\end{equation}
The powers match since $5=(2\cdot4+7)/3$. H\"older's
inequality gives Eq.~\eqref{prl:mass-interpolation}, with
$C$ independent of the number of states. The strict bound
on $\xi$ supplies the tolerance needed in the angular estimate.

The same H\"older estimate as Eq.~\eqref{em:holder} applies at
any real orders $p,q>2$. If $L_p(x)$ and $L_q(y)$ converge, it
gives convergence at order $(1-\theta)p+\theta q$ and mass
argument $(1-\theta)x+\theta y$. Hence
\begin{equation}
 r((1-\theta)p+\theta q)
 \ge(1-\theta)r(p)+\theta r(q),\qquad 0<\theta<1 .
 \label{app:convergence-lemma}
\end{equation}
The two limits giving the spin-three window are worked out in
Eqs.~\eqref{em:holder} and~\eqref{em:interval} of the End Matter.

For odd $\ell\ge5$, the neutral neighbors $a(\ell-1)$ and
$a(\ell+1)$ bound $b(\ell)$ from below by their midpoint.
Extrapolating from $a(\ell+1)$ and $a(\ell+3)$ gives the upper
endpoint of Eq.~\eqref{prl:all-odd-windows}. Let
$d(k)=a(k+2)-a(k)$ be the mass spacing between successive
even spins. Subtracting the lower endpoint from the upper gives
\begin{equation}
 \operatorname{width}\mathcal I(\ell)
 =\frac{d(\ell-1)-d(\ell+1)}{2}
 \longrightarrow 0 .
 \label{app:window-width}
\end{equation}
These spacings are positive by pole ordering and nonincreasing
by Eq.~\eqref{app:convergence-lemma}. They therefore converge,
so two successive spacings have a difference tending to zero.
The masses themselves tend to infinity because only finitely
many levels occur below any finite mass.

\paragraph{The extra odd moment from the high-energy bound.}
Subtract the linear term,
$\widehat{\mathcal M}_1(z,t)=\mathcal M_1(z,t)-z\partial_z\mathcal M_1(0,t)$.
The additional assumption of Ref.~\cite{Calisto2026} bounds
$|\widehat{\mathcal M}_1(iy,t)|$ by $C|y|^{2-\delta}$ at large
$|y|$, with $\delta>0$ and $C$ uniform near $t=0^-$. Closing the
fixed-transfer contour on the positive-energy poles gives the odd
moment with the same denominator as the graviton sum,
\begin{equation}
 \begin{aligned}
 \mathcal E_2(t)&=\sum_\nu E_\nu G_\nu(t)/D_\nu(t)^3,\\
 \mathcal O_2(t)&=\frac1{2\pi i}\int_{-i\infty}^{i\infty}
       \frac{\widehat{\mathcal M}_1(z,t)}{z^3}\,dz
       =\sum_\nu W_\nu G_\nu(t)/D_\nu(t)^3 .
 \end{aligned}
 \label{app:equal-mass-weight}
\end{equation}

To justify the forward limit, put $A_\nu=D_\nu(0)$.
On the imaginary axis, the subtracted pole pair contributes
$(W_\nu G_\nu/D_\nu^3)p_{D_\nu}(y)$ to the integral over $dy$,
where $p_a(y)=a/[\pi(a^2+y^2)]$ has unit integral.
For sufficiently small $Q$, $D_\nu(-q^2)\ge A_\nu/2$.
Using $|G_\nu|\le1$ and $|W_\nu|\le(j+1)E_\nu$ bounds the
integrand on any finite $y$ interval by
$(16/\pi)(j+1)\sum_\nu E_\nu/A_\nu^4$, finite by
Eq.~\eqref{em:forward-orders}. Together with the integrable
$|y|^{-1-\delta}$ tail, this keeps $\mathcal O_2(t)$ uniformly
bounded near $t=0^-$.

For the transfer average, replace $p_{D_\nu(-q^2)}$ by
$p_{A_\nu}$. The error has zero integral in $y$ and is absolutely
summable since $\|p_{D_\nu(-q^2)}-p_{A_\nu}\|_1\le q^2/A_\nu$
and $\sum_\nu E_\nu/A_\nu^4<\infty$. The remaining averaged
terms have absolute integrals bounded in sum by
$(j+1)\langle\mathcal E_2\rangle_Q$, since
$\langle G_\nu/D_\nu^3\rangle_Q\ge0$. Thus averaging
Eq.~\eqref{app:equal-mass-weight} gives
$\langle\mathcal O_2\rangle_Q=\sum_\nu W_\nu
\langle G_\nu/D_\nu^3\rangle_Q=O(Q^2)$, whereas
$\langle\mathcal E_2\rangle_Q$ tends to the positive graviton
residue. This gives the zero ratio in Eq.~\eqref{prl:odd-extra-sum}.

\section{Dependence on spacetime dimension}
\label{app:dimensions}
We specify when the window tests imply completeness, and give the
additional forward estimate needed in four dimensions.

\paragraph{$D\ge8$.}
The polarized elastic and species-changing relations for
$\chi_1A_j\to\chi_1A_j$ and $\chi_1A_j\to\chi_1C_j$ are used in
Sec.~\ref{em:shared} of the End Matter to obtain the shared neutral
masses in Eq.~\eqref{em:common}. Completeness follows if $\chi_1\bar\chi_1$
couples to no isospin-one particle at one odd spin $\ell\ge3$,
or if $M_1(\ell-1)\ge M_0(\ell)$ for one even $\ell\ge4$.

\paragraph{$5\le D\le7$.}
The scalar argument applies to $\chi_1\chi_1$ and $\chi_1A_j$
with scalar $A_j$. Its extension to arbitrary spinning $A_j$,
including identification of the physical exchanged spin, remains
open. If every isospin reached contains a scalar $A_j$, the
absence of one odd spin in $\chi_1\bar\chi_1$ permits iteration.
The mass-ordering test additionally requires a nonzero neutral
spin-$\ell$ pole at $t=M_0(\ell)^2$ in each
$\chi_1A_j\to\chi_1A_j$. Sharing this one level suffices for the mass-ordering test, while
using the whole spin-three window requires both $M_0(4)$ and
$M_0(6)$ to be shared.

\paragraph{$D=4$.}
For the scalar reactions above, forward three-subtracted relations
with the massless transfer poles removed give
\begin{equation}
 B_3(0)=\sum_\nu W_\nu/A_\nu^4<\infty,\qquad
 B_4(0)=\sum_\nu E_\nu/A_\nu^5<\infty .
 \label{app:d4-initial-moments}
\end{equation}
Here $A_\nu=D_\nu(0)$. The Legendre polynomials have nonnegative
Taylor coefficients about $1$, so Sec.~\ref{app:mass} gives
continuation from these moments. Bounded angular scales $\beta_\nu$
would give $G_\nu(t_0)\ge1/2$ for every retained pole at a common
$t_0<0$ close to zero. The fixed-transfer neutral sum would then give
\[
 \sum_\nu E_\nu A_\nu^{-3}
 \le 2\sum_\nu E_\nu G_\nu(t_0)/D_\nu(t_0)^3<\infty.
\]
Since $|G_\nu(t)|\le1$ and $D_\nu(t)\ge A_\nu/2$ near $t=0^-$,
this would bound the neutral curvature at its graviton pole.
The neutral-tower argument and the upper mass bound thus follow
as in Sec.~\ref{app:mass}.

For the lower endpoint assume, for every $\epsilon>0$,
\begin{equation}
 |\mathcal M_1^{\rm reg}(iR,0)|=O_\epsilon(R^{2+\epsilon})
 \qquad(R\to\infty),
 \label{prl:forward-odd-bound}
\end{equation}
where the massless transfer poles have been removed.
Subtract the slope at the origin by setting
$\widehat{\mathcal M}_1(z)=\mathcal M_1^{\rm reg}(z,0)
-z\partial_z\mathcal M_1^{\rm reg}(0,0)$. The odd pole sum gives
\begin{equation}
 -\frac{\widehat{\mathcal M}_1(iR)}{2iR^3}
 =\sum_\nu\frac{W_\nu}{A_\nu^2(A_\nu^2+R^2)} .
 \label{app:d4-imaginary-moment}
\end{equation}
Integrate against $R^{-\delta}dR$ for $0<\epsilon<\delta<1$.
Equation~\eqref{app:d4-initial-moments} controls the origin and
Eq.~\eqref{prl:forward-odd-bound} controls infinity. Each summand
is nonnegative when the successor is missing. Since
\[
 \int_0^\infty\frac{R^{-\delta}dR}{A^2+R^2}
 =\frac{\pi A^{-1-\delta}}{2\cos(\pi\delta/2)},
\]
this gives $\sum_\nu E_\nu A_\nu^{-3-\delta}\le
\sum_\nu W_\nu A_\nu^{-3-\delta}<\infty$, precisely the
forward moment needed for the lower endpoint in Eq.~\eqref{em:holder}.
Iteration still requires the scalar and neutral-sharing conditions
given above. The forward assumptions remain to be derived from
the fixed-negative-$t$ relations.

\section{Physical spin and changes of target}\label{app:targets}
To use a massive spinning particle as a target, we need polarization
averages with positive collision weights and at least one average
that retains the leading energy power of each exchanged pole.
In $D\ge8$ we construct the averages entering
Eqs.~\eqref{em:positive-polarized-harmonics} and~\eqref{em:spin-detection}
of the End Matter, including the species-changing amplitudes used in
Eq.~\eqref{em:CS}. The same construction
includes a massless scalar $\chi$ when isolated massless poles are
treated separately.

\paragraph{Controlling all polarizations.}
Every massive bosonic representation of $\mathrm{SO}(D-1)$ contains
a polarization invariant under the spatial rotations of a
five-dimensional spacetime subspace. The branching rule~\cite{Molev}
gives, in $D=8$,
\[
 (\lambda_1,\lambda_2,\lambda_3)
 \longmapsto(\lambda_2,\lambda_3,0)
 \longmapsto(\lambda_3,0)\longmapsto(0,0)
\]
along $\mathrm{SO}(7)\supset\mathrm{SO}(6)\supset
\mathrm{SO}(5)\supset\mathrm{SO}(4)$. Further restrictions
remove the extra entries for $D>8$. Such an invariant polarization
scatters as a scalar when the momenta lie in that subspace.

Rotations of this component span the finite polarization space
$V$. Choose finitely many unit components $e_i$ with
$\sum_i|e_i\rangle\langle e_i|\succeq c\mathbf1_V$, $c>0$.
They can be compared at one incident direction even for massive
$\chi$. In the rest frame of $A$, decompose a unit vector as
$n=n_U+n_\perp$, where $U$ is a spatial four-plane and $n_U\ne0$.
The five-dimensional Lorentzian subspace spanned by $U$ and
$(1,n_\perp)$ contains
\[
 k_U(\omega)=\omega(1,n_\perp)
 +\sqrt{\omega^2|n_U|^2-M(\chi)^2}\,(0,n_U/|n_U|).
\]
Its spatial direction approaches $n$ with error
$O(M(\chi)^2/\omega^2)$. Rotating the finitely many incidence
directions to $n$ preserves the projector bound with $c/2$ at high
energy. If $\mathcal R_\nu$ is the positive forward residue matrix
and $E_{\nu,i}=\langle e_i(\nu),\mathcal R_\nu e_i(\nu)\rangle$,
\begin{equation}
 \frac c2\Tr\mathcal R_\nu
 \le\Tr\!\left(\mathcal R_\nu
        \sum_i|e_i(\nu)\rangle\langle e_i(\nu)|\right)
 =\sum_iE_{\nu,i}.
 \label{app:polarization-trace}
\end{equation}
Here $e_i(\nu)$ is the rotated scalar component at the collision
energy of state $\nu$. The target and the produced particle carry
the same fixed momentum outside the subspace. Writing its squared
magnitude as $\kappa^2$ gives
\[
 M_{A,\mathrm{eff}}^2=M_A^2+\kappa^2,\qquad
 M_{\nu,\mathrm{eff}}^2=M_\nu^2+\kappa^2,
\]
so $D_{\nu,\mathrm{eff}}(0)=D_\nu(0)$ and the scalar forward
bound controls the full trace,
\[
 \sum_\nu\frac{\Tr\mathcal R_\nu}{D_\nu(0)^{p+1}}
 \le\frac2c\sum_i\sum_\nu
       \frac{E_{\nu,i}}{D_\nu(0)^{p+1}}<\infty,
 \qquad p>2,
\]
with the same treatment of finitely many low collision levels as
in the scalar argument.

\paragraph{Positive contractions and physical spin.}
An individual scalar component can lose the highest energy power
of an exchanged pole. To retain more polarization information,
let $E_p:V_p\to\mathcal H$ be isometric embeddings into a common
Hilbert space, independent of the scalar energy and covariant
under rotations. Their Gram kernel and contracted residue are
\begin{align}
 K(p',p)&=E_{p'}^\dagger E_p,\qquad E_p^\dagger E_p=\mathbf1,
 \nonumber\\
 R_\nu(n',n)&=\langle\Psi_\nu(n'),\Psi_\nu(n)\rangle,
 \nonumber\\
 \Psi_\nu(n)&=\sum_iT_\nu(n)e_i\otimes\overline{E_pe_i}.
 \label{app:polarization-gram}
\end{align}
Here $T_\nu(n)$ maps the incoming target polarizations to production
couplings at collision direction $n$, and $e_i$ is an orthonormal
basis. Expanding $\Psi_\nu$ in angular harmonics gives
Eq.~\eqref{em:positive-polarized-harmonics}. Each $r_{\nu L}$ is
the squared norm of a harmonic component, with
$\sum_Lr_{\nu L}=\Tr\mathcal R_\nu$. This preserves the forward bound.
On the physical angular interval Cauchy--Schwarz also gives
\[
 |R_\nu(x)|\le\Tr\mathcal R_\nu,\qquad
 \sum_\nu\frac{\Tr\mathcal R_\nu}{D_\nu(0)^{n+1}}<\infty,
 \qquad n\ge3.
\]
At fixed negative transfer, $D_\nu(t)$ and $D_\nu(0)$ are
comparable on the high-mass tail. These bounds allow contraction
and summation of the physical coefficient identities at every
order $n\ge3$. Since $K$ is independent of $z$, no separate
high-energy bound for the constructed contraction is required.

\paragraph{A finite family that detects the original spin.}
At each mass, sum degenerate exchanges before testing their residue,
\[
 \mathcal V_{M,\ell}^{AC}
 =\sum_{X:\,M_X=M,\,\ell_X=\ell}
       g_{\chi\bar\chi X}\,\mathcal V_{XA\bar C}.
\]
We construct kernels that detect every nonzero such vertex on a
finite list. Local mass finiteness makes this sufficient on any
finite transfer interval. All target polarizations are retained,
including coherences between components of a restricted representation.

First, positive analytic kernels span all matrices allowed by the
rotations fixing a target pair. In the final restricted dimension
$d\ge5$, let $X=\mathrm{SO}^+(1,d-1)/\mathrm{SO}(d-1)$ be the
unit-velocity hyperboloid and $V$ the full restricted polarization
space. For transitions use $V=V_A\oplus V_C$. The matrices commuting with the pair stabilizer
$H=\mathrm{SO}(d-2)$ form
$\mathcal A=\operatorname{End}_H(V)$.
Choose a basis $B_i$ satisfying Hermiticity under reversal of the
pair. Such matrices span $\mathcal A$ over $\mathbb C$: reversal
followed by the adjoint is an antilinear involution. Covariance
extends each $B_i$ to a self-adjoint kernel $T_i$ supported near a
fixed nonzero rapidity $\eta_0$, away from the diagonal.
Its integral operator commutes with Lorentz transformations and is
bounded by the Schur test, since that radial band has finite volume.

Let $U$ be the induced Lorentz representation and $\Phi_\epsilon$
a unit-integral radial bump at rest, with the polarization vectors
parallel transported radially. For sufficiently small support,
\[
 \Phi_\epsilon^\dagger\Phi_\epsilon=c_\epsilon\mathbf1,
 \qquad \Phi_\epsilon^\dagger T_i\Phi_\epsilon=0.
\]
For $C_i>\|T_i\|$ the following are exact isometric embeddings:
\begin{align}
 E_i&=\frac{(T_i+C_i\mathbf1)^{1/2}\Phi_\epsilon}
                {\sqrt{C_ic_\epsilon}},\nonumber\\
 E_i^\dagger U(a_{\eta_0})E_i
 &=\frac{\Phi_\epsilon^\dagger T_iU(a_{\eta_0})\Phi_\epsilon}
              {C_ic_\epsilon}.
 \label{app:gram-bump}
\end{align}
Here $a_\eta$ is a boost of rapidity $\eta$. The numerator tends
to $B_i$ as the support shrinks, so these matrices are independent
for one sufficiently small fixed $\epsilon$. Approximate their
finitely many columns by analytic vectors~\cite{Nelson}, average
over the compact rest rotations to restore covariance, and
normalize by $(E_i^\dagger E_i)^{-1/2}$. A sufficiently close
approximation preserves independence and isometry.
The resulting coordinate determinant $\Delta(\eta)$ is analytic
and nonzero at $\eta_0$. Near zero it has the form
$\Delta(\eta)=\eta^m h(\eta)$ with $h(0)\ne0$, so
\[
 \operatorname{span}_{\mathbb C}
 \{E_i^\dagger U(a_{i\theta})E_i\}=\mathcal A
 \quad(0<\theta<\delta).
\]
The finite family has a common analytic velocity neighborhood.
Its size $\delta>0$ depends on $V$, not on the effective target mass.

We next show that a nonzero physical-spin vertex has a nonzero
component in this matrix space. Use mostly-plus signature, put
$q=p_A-p_C$, $P=p_A+p_C$, and
$P_\perp=P-(P\cdot q)q/q^2$. Thus
\[
 q^2=-t,\qquad
 P_\perp^2=t-2(M_A^2+M_C^2)
             +\frac{(M_A^2-M_C^2)^2}{t}.
\]
A nonzero spin-$\ell$ vertex is detected by some transverse null
tensor $\zeta^{\otimes\ell}$ with
$x=\zeta\cdot P_\perp\ne0$ because these tensors span the exchanged
symmetric-traceless representation. The Gram determinant of $q,P_\perp,\zeta$ is $tx^2\ne0$.
Choose a unit vector $n_\perp$ perpendicular to all three. The
first removed direction
\[
 n=\frac{2\kappa_0}{x}\zeta+n_\perp
\]
has $n^2=1$, $n\cdot q=n\cdot\zeta=0$, and
$n\cdot P=2\kappa_0$. A complex Lorentz transformation maps it
to a real removed axis. This proves that restriction with fixed
real target momentum $\kappa_0$ cannot identically erase the
vertex when all target components are retained. Choose $\kappa_0$
so that $L=P_\perp^2-4\kappa_0^2<0$ at every pole on the finite
list. No bound on $P_\perp^2$ as $t\to0$ is needed.

After this restriction let $P_\perp$ denote the retained momentum
sum transverse to $q$, so $P_\perp^2=L$. Normalize $x=1$ and
write $\zeta=P_\perp/L+\xi$, so $\xi^2=-1/L$. The vertex is an
operator-valued polynomial $A(\xi)=\sum_{r=0}^{\ell}I_rY_r(\xi)$
on this sphere. Here $Y_r$ is a degree-$r$ spherical harmonic
and $I_r$ maps its rotation representation into the target matrix
space. For a second removed direction with extra momentum
$\kappa$, let $v$ be its component perpendicular to $P_\perp,q$.
The relations
$v^2=1-4\kappa^2/L$ and $\xi\cdot v=-2\kappa/L$ give
\[
 \gamma^2=\frac{(\xi\cdot v)^2}{\xi^2v^2}
               =\frac{4\kappa^2}{4\kappa^2-L}.
\]
Averaging over $H$, which fixes $v$, gives
\begin{equation}
 \Pi_HY_r(\xi)=
 \left(\frac{\xi^2}{v^2}\right)^{r/2}
 \frac{C_r^{\lambda}(\gamma)}{C_r^{\lambda}(1)}Y_r(v),
 \qquad \lambda=\frac{D-5}{2}.
 \label{app:spin-zonal}
\end{equation}
As $|\kappa|$ grows, $\gamma\to1$ and every factor for the finite
list of $r$ is nonzero. A nonzero $I_r$ is injective, because its
source is irreducible, and different $r$ have distinct rotation types.
Thus $\Pi_HA\ne0$. The nondegenerate trace pairing on
$\mathcal A$ and the Gram span detect it.

Along a retained scalar momentum curve
\[
 S(w)=w\zeta+
       \frac{t-4M(\chi)^2}{2w\zeta\cdot\bar\zeta}\bar\zeta,
 \qquad \bar\zeta^2=\bar\zeta\cdot q=0,
\]
where $\bar\zeta$ is a second null vector with
$\zeta\cdot\bar\zeta\ne0$, the residue has leading term
$w^\ell\mathcal V(\zeta^{\otimes\ell})$ and $z$ is linear in
$w$ at leading order. The kernel is independent of $S$.
For $\ell$ the largest nonzero spin at the pole in the chosen
charge and crossing projection, the surviving power of $w$ gives
the nonzero $z^\ell$ coefficient in Eq.~\eqref{em:spin-detection}.
A positive mixture of the finite kernels retains all
listed leading coefficients: their zeros are finitely many proper
hyperplanes in the mixing weights. The construction uses the
physical polarized and crossed dispersion family assumed in the
Letter, and the conjugate Gram construction gives the same positivity
in the crossed channel.

\paragraph{Analyticity for different target masses.}
Choose the Gram family and $\delta$ before increasing $\kappa$.
The restricted representation $V$ stays fixed, whereas the
effective masses $u,v$ grow as $|\kappa|$. On any fixed complex
transfer disk,
\begin{equation}
 \begin{aligned}
 c&=\frac{u^2+v^2-t}{2uv}=1+O(\kappa^{-2}),\\
 y&=\epsilon e_++\frac{c^2-1}{2\epsilon}e_-,
 \qquad\epsilon=|\kappa|^{-1},
 \end{aligned}
 \label{app:unequal-analytic-frame}
\end{equation}
with $e_\pm^2=0$ and $e_+\cdot e_-=1$.
The velocities $(1,0),(c,y)$ obey $y^2=c^2-1$ and remain
$O(|\kappa|^{-1})$ from the rest frame, uniformly on the disk.
They therefore lie in the fixed analytic neighborhood. At the
finitely many positive pole masses the relative rapidity is small,
nonzero and imaginary, where the Gram span applies.

For completeness, a second orthogonal null pair $f_\pm$, with
$f_+\cdot f_-=1$, gives an analytic scalar-momentum chart. Set
$\nu=-P\cdot S=2z$ and
\[
 \begin{aligned}
 S^0&=\frac{\nu}{2u},\qquad h=\frac{c\nu}{2u}-\frac{\nu}{2v},\\
 S_{\rm sp}&=\frac h\epsilon e_-+f_+
       +\frac{t-4M(\chi)^2+(S^0)^2}{2}f_- .
 \end{aligned}
\]
Then $S\cdot q=0$ and $S^2=t-4M(\chi)^2$ with no singularity
at equal velocities. Four spatial directions suffice. Thus the
complete contraction has an analytic kinematic continuation on the
disk, while the physical poles remain. The finite simultaneous
detection above lets the scalar moment argument identify original
spins, rather than only spins visible in a scalar restriction.

The mass shift used in Eq.~\eqref{em:CS} follows from the exact
collision kinematics. At collision mass squared $\mu$ the scalar has
energy $\varepsilon_i$ and momentum $k_i$ in channel $\chi i$,
\[
 \varepsilon_i=\frac{\mu+M(\chi)^2-M(i)^2}{2\sqrt\mu},
 \qquad k_i=\sqrt{\varepsilon_i^2-M(\chi)^2},\quad i=A,C .
\]
Then $\delta_\mu=2(\varepsilon_A\varepsilon_C-k_Ak_C-M(\chi)^2)
\to0$. For either elastic channel the angular sum at each complete
mass level is the continuation of its physical analytic residue.
Removing finitely many complete levels leaves the transfer pole
unchanged, as used in Sec.~\ref{em:shared} of the End Matter.

\end{document}